\documentclass[lettersize,journal]{IEEEtran}
\usepackage{amsfonts, amssymb, amsmath}
\usepackage{algorithm}
\usepackage{algpseudocode}
\usepackage{array}
\usepackage[caption=false,font=normalsize,labelfont=sf,textfont=sf]{subfig}
\usepackage{textcomp}
\usepackage{stfloats}
\usepackage{url}
\usepackage{verbatim}
\usepackage{graphicx}
\usepackage{cite}
\usepackage[utf8]{inputenc}
\usepackage{hyperref}
\usepackage[all]{hypcap}
\usepackage{tikz}
\usepackage{comment}
\usepackage{pdfrender}

\usepackage{todonotes}
\usepackage{mathrsfs}
\usepackage{amsthm}
\usepackage{enumitem}
\usepackage{standalone}
\usepackage{fontawesome5}
\usepackage[normalem]{ulem}
\usepackage{adjustbox}
\usepackage{float}
\usepackage{pgfplots}
\usepackage{mathtools}
\usepackage[normalem]{ulem} 
\usepackage{xcolor} 
\definecolor{orange}{RGB}{210,105,30}
\newcommand{\stextrm}[1]{\scriptscriptstyle\textrm{#1}}
\setlist[enumerate]{leftmargin=*, align=left}
\usetikzlibrary{arrows.meta,positioning,plotmarks}
\usepgfplotslibrary{groupplots}
\pgfplotsset{compat=1.18}
\newcommand{\norm}[1]{\lVert #1 \rVert}
\newtheorem{theorem}{Theorem}

\theoremstyle{definition}

\theoremstyle{remark}

\allowdisplaybreaks
\newcommand{\zeUU}[2]{\zeta^{\stextrm{UAV}_{#1}}_{\stextrm{UAV}_{#2}}}
\newcommand{\zeFH}[2]{\zeta^{\stextrm{UAV}_{#1}}_{\stextrm{UE}_{#2}}}
\newcommand{\zeBH}[2]{\zeta^{\stextrm{UAV}_{#1}}_{\stextrm{BH}_{#2}}}
\newcommand{\zeFHv}[1]{\pmb{\boldsymbol{\zeta}}_{#1}^{\stextrm{FH}}}
\newcommand{\zeBHv}[1]{\pmb{\boldsymbol{\zeta}}_{#1}^{\stextrm{BH}}}
\newcommand{\zeFHp}[1]{\smash[t]{\mathring{\pmb{\boldsymbol{\zeta}}}}_{#1}^{\stextrm{FH}}}
\newcommand{\pUE}[1]{p^{\stextrm{UE}}_{#1}}
\newcommand{\pUAV}[1]{p^{\stextrm{UAV}}_{#1}}
\newcommand{\pUEv}[1]{\mathbf{p}_{#1}^{\stextrm{UE}}}
\newcommand{\pUAVv}{\mathbf{p}^{\stextrm{UAV}}}
\newcommand{\qUAV}[1]{\mathbf{q}_{\stextrm{UAV}_{#1}}}

\newcommand{\qBH}[1]{\mathbf{q}_{\stextrm{BH}_{#1}}}
\newcommand{\qUAVprev}[1]{\mathring{\mathbf{q}}_{\stextrm{UAV}_{#1}}}
\newcommand{\GFH}[1]{G^{\stextrm{FH}}_{#1}}
\newcommand{\GBH}[1]{G^{\stextrm{BH}}_{#1}}
\newcommand{\rFH}[1]{r^{\stextrm{FH}}_{#1}}
\newcommand{\rBH}[1]{r^{\stextrm{BH}}_{#1}}
\newcommand{\rFHUB}[1]{r_{#1}^{\stextrm{FH,UB}}}
\newcommand{\chiUB}[1]{\chi_{#1}^{\stextrm{UB}}}
\newcommand{\FOTE}{\mathrm{FOTE}}
\newcommand{\supT}{\stextrm{(T)}}
\newcommand{\supS}{\stextrm{(S)}}
\newcommand{\supUB}{\stextrm{UB}}
\begin{document}
	\title{\huge Joint Uplink Scheduling and Trajectory Optimization in Multi-UAV Networks With Backhaul Constraint Aggregation}
	\author{Mohammadsadra Rastravesh and Amir Masoud Rabiei%
		\thanks{\textit{(Corresponding author: Amir Masoud Rabiei.)}}%
		\thanks{Mohammadsadra Rastravesh and Amir Masoud Rabiei are with the School of Electrical and Computer Engineering, College of Engineering, University of Tehran, Tehran, Iran (e-mail: \{mo.sa.rastravesh, rabiei\}@ut.ac.ir).}%
		\thanks{Amir Masoud Rabiei is also with the Department of Electrical and Computer Engineering, University of Alberta, Edmonton, AB, Canada (e-mail: am.rabiei@ualberta.ca).}}
	\maketitle
	%
	\begin{abstract}
		Unmanned aerial vehicle (UAV)-assisted wireless networks enable agile coverage and on-demand capacity, yet their operation is constrained by inter-UAV and inter-user interference, heterogeneous backhaul opportunities and bottlenecks, and the need for implementable slot-level schedules.
		We consider a multi-UAV, multi-band uplink with multiple candidate backhaul donors and formulate a mixed-integer, nonconvex optimization problem that couples binary user--band scheduling, UAV trajectories, power allocation, and backhaul feasibility.
		To address this problem, an alternating-optimization framework based on successive convex approximation is developed
		in which feasibility is preserved at every iterate and monotone improvement of a network utility toward a limit point is guaranteed.
		We show that replacing per-backhaul feasibility constraints with a convexly aggregated backhaul constraint is lossless in optimal value and permits principled backhaul selection after solving the aggregated problem.
		Two scheduling heuristics are investigated to reduce reliance on mixed-integer programming: (i) a lightweight one-hot reward {that induces exact binary scheduling decisions}, and (ii) a band-separation bypass through which initial scheduling assignments are selected and are subsequently frozen while trajectories and powers are optimized.
		Simulation results show that the bypass-based method that modifies proportional-fair weights only during initial scheduling achieves an approximately $11\%$ higher accumulated sum-rate than the mixed-integer baseline in the considered scenario.
	\end{abstract}
	\section{Introduction}
	\par \IEEEPARstart{T}{he} past decade has seen increased interest in unmanned aerial vehicle (UAV)-enabled wireless networks for coverage extension, capacity boost, and rapid on-demand deployment. {Key trade-offs involve mobility versus energy consumption, line-of-sight (LoS) connectivity versus interference, and improved LoS probability versus increased propagation distance at higher altitudes} \cite{zeng2016wireless,zeng2019accessing}.
	\par  {A well-established line of research considers joint trajectory and communication design in multi-UAV systems. These studies often maximize minimum throughput or sum-rate subject to user association and power constraints. Alternating optimization (AO) and successive convex approximation (SCA) are commonly used to address the nonconvex blocks \cite{wu2018joint}.}
	\par  {Many UAV resource-allocation studies adopt orthogonal frequency division multiple access (OFDMA) and allow each user a fraction of the available bandwidth or time in each slot \cite{wu2018common,zeng2021trajectory}. Although fractional scheduling relaxations are mathematically convenient and may provide useful upper bounds, practical implementation requires fine subcarrier allocation, time-sharing, or rounding. These procedures may increase complexity or lead to infeasible schedules. Direct binary scheduling can therefore provide a closer match between the optimization model and practical resource allocation.}
	\par  {Existing UAV models often neglect backhaul constraints or assume a single fixed backhaul or multiple non-interfering backhauls \cite{cicek2020backhaul,hu2021urban,wu2018joint}. Integrated access and backhaul (IAB) and aerial mesh architectures use millimeter-wave, free-space optical, or in-band self-backhaul links \cite{zhang2021survey,sabzehali2022optimizing,alzidaneen2019resource}. These studies motivate the joint design of interference-coupled backhaul options, UAV trajectories, powers, and user--band scheduling.}	
	\subsection{Motivation and Related Works}
	\subsubsection{Problem Formulation}
	\par  {Existing multi-UAV formulations jointly optimize trajectories and resource allocation \cite{wu2018joint,ge2024joint}, or placement and allocation \cite{nikooroo2024optimization}. Other approaches use artificial bee colony optimization for 3D deployment \cite{zhang20213d} or learning-based fairness-aware trajectory and resource allocation \cite{qin2021distributed}.}
	\par To the best of our knowledge, the specific combination considered here---multi-backhaul, multi-band, multi-UAV joint scheduling, trajectory design, power optimization, and backhaul selection---has not previously appeared in the literature.
	{More importantly, the combination of these elements creates a mixed-binary nonconvex problem in which scheduling, interference, trajectory, power, and backhaul feasibility cannot be optimized independently.}
	\subsubsection{Scheduling}
	\par  {Several techniques have been proposed to obtain binary scheduling decisions. Conventional optimization approaches include mixed-integer programming (MIP) with off-the-shelf solvers \cite{alzidaneen2019resource} and difference-of-convex (DC) surrogates with penalty terms \cite{yi20233,xu2022uav}. Other approaches include quantum annealing \cite{vista2023hybrid,jeong2025quantum}, Hungarian- or Gale--Shapley-style matching \cite{wei2024user,ma2023time}, and reinforcement learning with discrete action spaces \cite{cheng2024learning}. Simpler heuristics such as rounding and greedy selection may suffer from feasibility violations or severe suboptimality.}
	\par  {Most of these approaches address standalone scheduling problems and do not readily accommodate the coupling between binary scheduling and continuous trajectory, power, and backhaul variables. Their integration into an iterative optimization framework may also increase computational cost or compromise feasibility. We propose two problem-tailored heuristics that promote nearly binary assignments and reduce the need for repeated mixed-integer optimization. One of the heuristics substantially reduces this need and maintains competitive solution quality in the considered scenarios.}
	\subsubsection{Backhaul}
	\par  {Although various backhaul configurations have been studied in UAV-assisted networks, relatively few studies explicitly consider multiple candidate backhaul nodes within the same service area. For example, \cite{alzidaneen2019resource} introduces binary variables for backhaul selection and formulates the resulting problem as an integer linear program (ILP).}
	\par  {Similarly, \cite{cicek2020backhaul} initially considers multiple candidate backhauls in an ILP formulation but ultimately selects the nearest backhaul for each aerial base station (BS). In contrast, we consider a network in which multiple candidate backhauls share resources. We derive a low-complexity selection scheme that can be integrated into the optimization procedure with interior-point solvers.}
	\subsection{Contributions}
	Our main contributions are as follows:
	\begin{enumerate}
		\item  {\textit{Aggregated backhaul equivalence.} Theorem~\ref{thm:1} establishes that the original per-backhaul constraints and a single weighted aggregated constraint are equivalent in optimal value. The backhaul centers that can support the access-link traffic can be identified explicitly after the aggregated problem is solved.}
		\item \textit{Two practical mechanisms for binary scheduling without MIP.}
		\begin{enumerate}[label=(\alph*),leftmargin=*]
			\item \textsl{Reward method:} We augment the per-slot objective with a linearized $\ell_2^2$ ``one-hot'' reward that promotes binary scheduling. {With a sufficiently large weight} a consistent binary schedule is achieved throughout the simulations. In practice, small rewards suffice to induce binary schedules while minimally perturbing the primary objective.
			\item \textsl{Band-separation bypass:} By temporarily dropping the backhaul coupling and relaxing membership constraints, the scheduling subproblem reduces to a linear program, {where binary solutions exist.} We introduce band-dependent weights to encourage binary solutions
			{and temporarily emphasize proportional-fair priorities during the initial scheduling step. We then \emph{freeze} the initial schedule and optimize the trajectory and power variables. In the reported simulations, the bypass approach yields consistent one-hot solutions and fairness comparable to the selected MIP baseline.}
		\end{enumerate}
		\item  {\textit{Monotone objective enhancement with feasibility preservation.} Tailored first-order bounds yield conservative trajectory and power subproblems. Under suitable initialization and regularity conditions, the proposed AO objective sequence is nondecreasing and converges to a finite value.}
	\end{enumerate}
	\subsection{Paper Organization}
	\par The remainder of this paper is organized as follows. Section~\mbox{\ref{sec:sysfor}} presents the system model and optimization problem. Section~\mbox{\ref{sec:sol}} introduces the proposed iterative framework, which alternates among the fronthaul scheduling, trajectory optimization, and joint power allocation and backhaul scheduling subproblems, followed by the overall algorithm and convergence analysis. Section~\mbox{\ref{sec:sim}} presents numerical results and performance comparisons across multiple configurations.
	Finally, Section~\ref{sec:con} concludes the paper.
	
	\section{\small SYSTEM MODEL AND PROBLEM FORMULATION} \label{sec:sysfor}
	\par
\begin{figure}[t]
		\centering
			\begin{tikzpicture}[x=1cm,y=1cm,>=Stealth]
		\colorlet{bb}{blue!70!black}
		\colorlet{rr}{red!75!black}
		\colorlet{gg}{green!70!black}
		
		\fill[blue!10] (8,4) ellipse [x radius=7.6, y radius=3.7];
		\draw[dashed]  (8,4) ellipse [x radius=7.6, y radius=3.7];
		
		\tikzset{
			phone/.style={font=\fontsize{13pt}{13pt}\selectfont, text=black},
			tower/.style={font=\fontsize{18pt}{18pt}\selectfont, text=black},
			uav/.style={font=\fontsize{22pt}{22pt}\selectfont, text=black},
		}
		
		\node[tower,rotate=0] (tL) at (0.9,6.3)  {\faIcon{broadcast-tower}};
		\node[tower,rotate=0] (tR) at (15.3,1.2) {\faIcon{broadcast-tower}};
		
		\node[uav,inner sep=0pt] (d1) at (2,3.0)  {\includestandalone[mode=tex,scale=0.2]{figures/quad}};
		\node[uav,inner sep=0pt] (d2) at (8.3,8)  {\includestandalone[mode=tex,scale=0.2]{figures/quad}};
		\node[uav,inner sep=0pt] (d3) at (14.0,3.0) {\includestandalone[mode=tex,scale=0.2]{figures/quad}};
		
		\node[phone] (p1) at (7,6)  {\faIcon{mobile-alt}};
		\node[phone] (p2) at (6.9,2.2)  {\faIcon{mobile-alt}};
		\node[phone] (p3) at (8.6,3.5)  {\faIcon{mobile-alt}};
		\node[phone] (p4) at (10.2,7) {\faIcon{mobile-alt}};
		\node[phone] (p5) at (10.5,1.5)  {\faIcon{mobile-alt}};
		\node[phone] (p6) at (14,6) {\faIcon{mobile-alt}};
		\node[phone] (p7) at (3.9,5.1)  {\faIcon{mobile-alt}};
		\node[phone] (p8) at (4.8,2.0)  {\faIcon{mobile-alt}};

		\draw[->,line width=2.5pt,bb, ] (d2) -- (tL);		
		\draw[->,line width=2.5pt,bb] (d1) -- (tL);
		\draw[->,line width=2.5pt,bb] (d3) -- (tR);
		
		\draw[->,line width=1pt,bb,dash pattern=on 6pt off 4pt] (d1) -- (tR);
		\draw[->,line width=1pt,bb,dash pattern=on 6pt off 4pt] (d3) -- (tL);
		
		\draw[->,very thick,rr] (p4) -- (d2);
		\draw[->,very thick,rr] (p5) -- (d3);
		\draw[->,very thick,gg] (p2) -- (d1);
		\draw[->,very thick,rr] (p8) -- (d1);
		\draw[->,very thick,gg] (p1) -- (d2);
		\draw[->,very thick,gg] (p6) -- (d3);
		
		\draw[->,very thick,rr,dash pattern=on 6pt off 4pt] (p5) -- (d2);
		\draw[->,very thick,rr,dash pattern=on 6pt off 4pt] (p4) -- (d3);
		\draw[->,very thick,gg,dash pattern=on 6pt off 4pt] (p6) -- (d2);
		\draw[->,very thick,gg,dash pattern=on 6pt off 4pt] (p1) -- (d3);
		
		\begin{scope}[]
			\draw[->,line width=2.5pt,bb] (0,-0.2) -- +(5,0) ;
			\draw[->,very thick,rr] (6,0) -- +(5,0) ;
			\draw[->,very thick,gg] (6,-0.4) -- +(5,0) ;
			\draw[->,very thick,rr,dash pattern=on 6pt off 4pt] (12,0.4) -- +(5,0) ;
			\draw[->,very thick,gg,dash pattern=on 6pt off 4pt] (12,0) -- +(5,0) ;
			\draw[->,very thick,bb,dash pattern=on 6pt off 4pt] (12,-0.4) -- +(5,0) ;
		\end{scope}

		\begin{scope}
			\begin{scope}[x={(current bounding box.south east)}, y={(current bounding box.north west)}]
				\node[font=\Large, anchor=north] at (0.15, -0.05) {Backhaul Link};
				\node[font=\Large, anchor=north] at (0.50, -0.03) {Fronthaul Signal Links};
				\node[font=\Large, anchor=north] at (0.85, -0.01) {Interference Across Links};
			\end{scope}
		\end{scope}
	\end{tikzpicture}
		\caption{Multi-UAV communication system with quadcopter UAVs and multiple backhaul centers.}
		\label{fig:system-model}
	\end{figure}
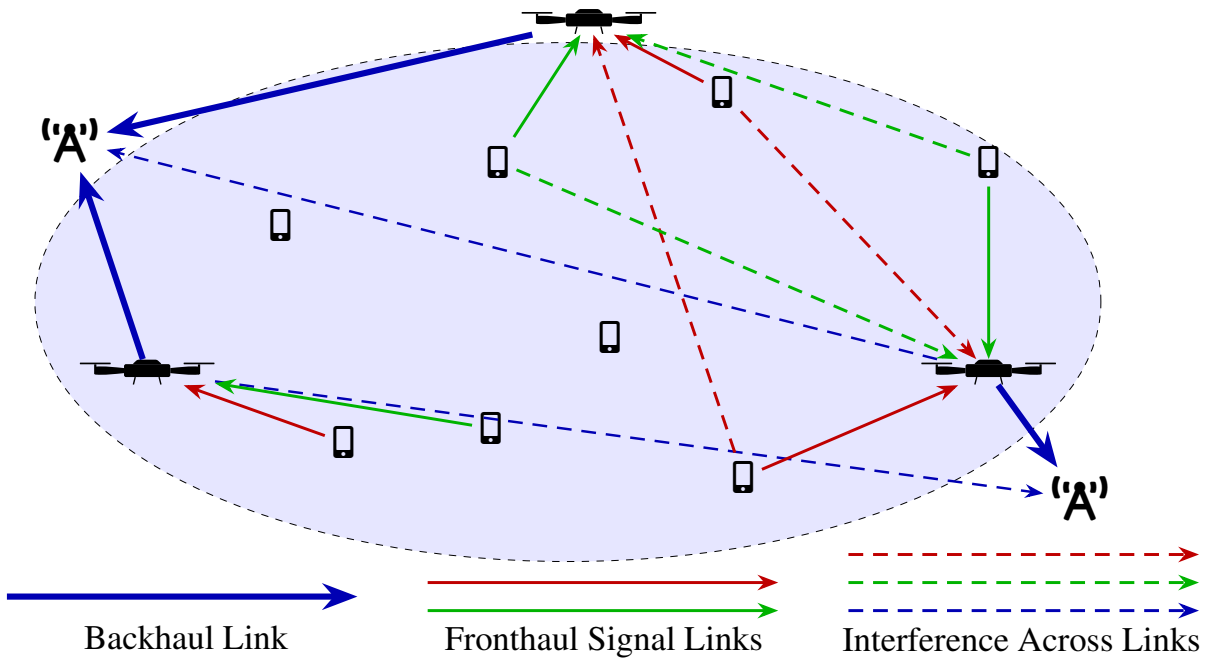

  {We consider the wireless uplink system illustrated in Fig.~\ref{fig:system-model}, in which $M$ UAVs operate as aerial BSs to serve $K$ ground users over $B$ globally shared, mutually orthogonal fronthaul frequency bands. The UAVs connect to the core network through $D$ candidate backhaul centers in the service area. The fronthaul bands are shared among all UAVs, while a single backhaul frequency band is shared among all UAVs and is orthogonal to the fronthaul bands.}
	\par  {In each time slot, the system adjusts UAV positions, transmit powers, and user--UAV assignments in response to network conditions. The total traffic received by each UAV must be supported by an available backhaul connection. The objective is to provide fair uplink service over a potentially unbounded operational horizon without a prescribed terminal time.}
	\subsection{System Model}
	\par Let $\mathcal{V}=\{1,\ldots,M\}$, $\mathcal{U}=\{1,\ldots,K\}$, $\mathcal{B}=\{1,\ldots,B\}$, and $\mathcal{D}=\{1,\ldots,D\}$ denote the sets of UAV, UE, frequency-band, and backhaul indices, respectively.
	\par  
	{User locations are assumed fixed within each time slot but may change between slots. Let $\rFH{ijk}[n]$ denote the uplink rate from user $j$ to UAV $i$ on band $k$ in slot $n$. User priorities are represented by the weighted rates $W_j[n]\rFH{ijk}[n]$, where the proportional-fair weights depend on historical rates \cite{kelly1997charging,jalali2000data,kushner2004convergence,stolyar2005asymptotic} as}
	\begin{equation}
		W_{j}[n] = \frac{1}{\frac{1-\beta}{W_{j}[n-1]}+\beta r^{\stextrm{UE}}_{j}[n-1]}.
	\end{equation}
	\par  {Here, $r^{\stextrm{UE}}_j[n]$ denotes the total uplink rate of user $j$ in slot $n$. The weight $W_j[n]$ is inversely related to the historical average rate of that user. Thus, users that have received relatively little service are assigned higher scheduling priorities.}
	{The parameter $\beta\in(0,1)$ determines the responsiveness of the weights to recent rates. A small $\beta$ produces smoother priorities, whereas a large $\beta$ assigns greater importance to recent service.}
	\par Throughout this paper, we assume that the UAVs fly at a fixed altitude $H$. Note that altitude optimization can also be included by extending the UAV location variables and the corresponding mobility constraints, but it is omitted here to keep the formulation simpler. Let $\textrm{X}$ denote a network node, such as $i$th UAV ($\textrm{UAV}_i$), $j$th user equipment ($\textrm{UE}_j$), or $d$th backhaul ($\textrm{BH}_d$). The 2D horizontal coordinate of node $\textrm{X}$ in time slot $n$ is denoted by $\mathbf{q}_{\stextrm{X}}[n]$. The squared horizontal distance between nodes $\textrm{X}$ and $\textrm{Y}$ at time slots $m$ and $n$, respectively, is defined as \begin{equation}\zeta^{\stextrm{X}}_{\stextrm{Y}}[m,n]\triangleq\norm{\mathbf{q}_{\stextrm{X}}[m]-\mathbf{q}_{\stextrm{Y}}[n]}^2. \label{eq:squared_distance}\end{equation} For stationary nodes, $\mathbf{q}_{\stextrm{X}}[n]=\mathbf{q}_{\stextrm{X}}$ for all $n$. The UAV trajectories are subject to
	\begin{subequations}
		\begin{align}
			\zeUU{i}{i}[n,n-1] &\le \epsilon_{\stextrm{max}}^2, \quad \forall i\in\mathcal{V}, \label{eq:speed} \\
			\zeUU{i}{j}[n,n] &\ge d_{\stextrm{min}}^2, \quad \forall i,j\in\mathcal{V},~i\ne j. \label{eq:safety}
		\end{align}
	\end{subequations}
	Constraint \eqref{eq:speed} limits the displacement of each UAV between consecutive time slots, where $\epsilon_{\stextrm{max}}$ is the maximum permitted displacement per slot. Constraint \eqref{eq:safety} maintains a minimum separation distance $d_{\stextrm{min}}$ between UAVs.
	\par  {Let $\alpha_{ijk}[n]\in\{0,1\}$ denote the binary fronthaul scheduling variable, which equals one if user $j$ is scheduled by UAV $i$ on band $k$ in slot $n$, and zero otherwise. The resulting scheduled uplink rate is $\alpha_{ijk}[n]\rFH{ijk}[n]$. Each UAV can serve at most one user per frequency band in each time slot, i.e.,}
	\begin{equation}
		\sum_{j=1}^{K}\alpha_{ijk}[n] \le 1,\quad \forall i\in\mathcal{V},~\forall k\in\mathcal{B}.
		\label{eq:UAV_sched}
	\end{equation}
	Each user can be served by at most one UAV--band pair in a time slot, i.e.,
	\begin{equation}
		\sum_{i=1}^{M}\sum_{k=1}^{B}\alpha_{ijk}[n] \le 1,\quad \forall j\in\mathcal{U}.
		\label{eq:user_sched}
	\end{equation}
	\par In time slot $n$, let $\pUE{jk}[n]$ denote the transmit power of user $j$ on frequency band $k$, and let $\pUAV{i}[n]$ denote the backhaul transmit power of UAV $i$. We also define the UAV power vector $\pUAVv[n]\triangleq[p_1^{\stextrm{UAV}}[n],\ldots,p_M^{\stextrm{UAV}}[n]]^\mathsf{T}$. {The transmit-power constraints are as follows:}
	\begin{subequations}
		\begin{align}
			\sum_{k=1}^{B} \pUE{jk}[n] &\le \rho_{\stextrm{max}}, \quad \forall j\in\mathcal{U}, \label{eq:powf}\\
			\pUAV{i}[n] &\le \rho_{\stextrm{max}}, \quad \forall i\in\mathcal{V}. \label{eq:powb}
		\end{align}
	\end{subequations}
	All power-allocation variables are nonnegative.  
	{For simplicity, UE and UAV backhaul transmissions share the same power limit $\rho_{\stextrm{max}}$. Different limits can be imposed in \eqref{eq:powf} and \eqref{eq:powb} without changes to the optimization framework.}
	\par We assume $D \ge M$ and introduce nonnegative variables $z_{id}[n]$ associated with the link between UAV $i$ and backhaul center $d$, located at $\qBH{d}$ . The achievable rate of this link is denoted by $\rBH{id}[n]$. The variables satisfy
	\begin{equation}
		\sum_{d=1}^{D}z_{id}[n]=1,\quad \forall i\in\mathcal{V}.
		\label{eq:backhaul2}
	\end{equation}
	{Unlike $\alpha_{ijk}[n]$, the variables $z_{id}[n]$ may take fractional values. A positive $z_{id}[n]$ activates the feasibility condition for backhaul $d$, whereas a zero value makes the condition inactive. If several of these variables are positive, each corresponding backhaul must support the entire access-link rate of UAV $i$.}
	\par Since UAV--backhaul transmissions share the same frequency band, they cause mutual interference. To ensure that the  aggregate fronthaul rate served by UAV $i$ is supported by each active candidate backhaul, the following constraint is imposed
	\begin{multline}
		z_{id}[n]\Bigg[\bigg(\sum_{j=1}^{K}\sum_{k=1}^{B}\alpha_{ijk}[n]\rFH{ijk}[n]\bigg)-\rBH{id}[n]\Bigg] \le 0, \\
		\quad \forall i\in\mathcal{V},~\forall d\in\mathcal{D},
		\label{eq:backhaul1}
	\end{multline}
	where
	\begin{subequations}
		\begin{align}
			\rBH{id}[n] &= \Phi_d(\pUAVv[n],\zeBHv{d}[n]) \nonumber\\
			&\quad-\Psi_{id}(\pUAVv[n],\zeBHv{d}[n]), \label{eq:backhaul_rate}\\
			\mathcal{S}_d[n] &\triangleq\sum_{\ell=1}^{M}\pUAV{\ell}[n]\GBH{\ell d}[n]+\sigma^2, \label{eq:BH_S_total}\\
			\mathcal{N}_{id}[n] &\triangleq\mathcal{S}_d[n]-\pUAV{i}[n]\GBH{id}[n], \label{eq:BH_N_interf}\\
			\Phi_d(\pUAVv[n],\zeBHv{d}[n]) &\triangleq\mathcal{W}\log_2\mathcal{S}_d[n], \label{eq:backhaul_phi}\\
			\Psi_{id}(\pUAVv[n],\zeBHv{d}[n]) &\triangleq\mathcal{W}\log_2\mathcal{N}_{id}[n], \label{eq:backhaul_psi}\\
			\zeBHv{d}[n] &\triangleq\big[\zeBH{1}{d}[n,n],\ldots,\zeBH{M}{d}[n,n]\big]^\mathsf{T}\text{}{.} \label{eq:backhaul_zeta}
		\end{align}
	\end{subequations}
	{Here, $\sigma^2$ is the additive white Gaussian noise (AWGN) power, $\mathcal W$ is the bandwidth of each access and backhaul band, and $\GBH{\ell d}[n]$ is the UAV--backhaul channel power gain. The total received power $\mathcal S_d[n]$ and interference-plus-noise power $\mathcal N_{id}[n]$ are shorthand expressions, not independent variables.}
	\par For simplicity, we employ the free-space path-loss (FSPL) channel model.
	%
	Under this model, the channel power gain between UAV $i$ and user $j$ is 
	\begin{subequations}
		\begin{equation}
			\GFH{ij}[n]
			=\frac{\rho_0}{H^2+\zeFH{i}{j}[n,n]},
			\label{eq:channel_model}
		\end{equation}
		where $\rho_0$ is the reference channel power gain at a distance of one meter. Similarly,
		\begin{equation}
			\GBH{id}[n]
			=\frac{\rho_0}{H^2+\zeBH{i}{d}[n,n]}.
		\end{equation}
	\end{subequations}
	\subsection{Problem Formulation}
	\par The signal-to-interference-plus-noise ratio (SINR) at UAV $i$ for the transmission of user $j$ on frequency band $k$ in time slot $n$ is given by
	\begin{equation}
		\gamma_{ijk}[n]=\frac{\pUE{jk}[n]\GFH{ij}[n]}{\sum_{\ell=1,\,\ell\neq j}^{K}\pUE{\ell k}[n]\GFH{i\ell}[n]+\sigma^2}.
		\label{eq:SINR}
	\end{equation}
	\par Defining ${\bf A}=\{\alpha_{ijk}[n]:i\in\mathcal{V},j\in\mathcal{U},k\in\mathcal{B}\}$ as the set of fronthaul scheduling variables, ${\bf Q}=\{\qUAV{i}[n]:i\in\mathcal{V}\}$ as the set of UAV locations, ${\bf P}=\{\pUE{jk}[n],\pUAV{i}[n]:i\in\mathcal{V},j\in\mathcal{U},k\in\mathcal{B}\}$ as the set of user and UAV transmit-power variables, and ${\bf Z}=\{z_{id}[n]:i\in\mathcal{V},d\in\mathcal{D}\}$ as the set of backhaul variables, the achievable rate of the uplink from user $j$ to UAV $i$ over frequency band $k$ in time slot $n$ is
	\begin{equation}
		\rFH{ijk}[n]=\mathcal{W}\log_{2}\big(1+\gamma_{ijk}[n]\big)\text{}
		\label{eq:individual_rate}
	\end{equation} where $\mathcal{W}$ is the bandwidth for both fronthaul and backhaul shared frequency bands. Without loss of optimality, we remove it from both the objective function and backhaul constraint for the rest of the paper. 
	\par 
	\par The optimization problem in time slot $n$ is formulated as
	\begin{subequations}\label{eq:original_optimization}
		\begin{flalign}
			\max_{\mathbf{A},\mathbf{Q},\mathbf{P},\mathbf{Z}}\quad &\sum_{i=1}^{M}\sum_{j=1}^{K}\sum_{k=1}^{B}W_j[n]\alpha_{ijk}[n]\rFH{ijk}[n] && \label{eq:o2_obj}\\
			\textrm{s.t.:~}\quad &\sum_{j=1}^{K}\alpha_{ijk}[n]\leq1,\quad \forall i\in\mathcal{V},~\forall k\in\mathcal{B}, && \label{eq:o2_cons1}\\
			&\sum_{i=1}^{M}\sum_{k=1}^{B}\alpha_{ijk}[n]\leq1,\quad \forall j\in\mathcal{U}, && \label{eq:o2_cons2}\\
			&\alpha_{ijk}[n]\in\{0,1\},\quad \forall i\in\mathcal{V},~\forall j\in\mathcal{U},~\forall k\in\mathcal{B}, && \label{eq:o2_cons3}\\
			&\zeUU{i}{i}[n,n-1]\leq\epsilon_{\stextrm{max}}^{2},\quad \forall i\in\mathcal{V}, && \label{eq:o2_cons4}\\
			&\zeUU{i}{j}[n,n]\geq d_{\stextrm{min}}^{2},\quad \forall i,j\in\mathcal{V},~i\neq j, && \label{eq:o2_cons5}\\
			&\sum_{k=1}^{B}\pUE{jk}[n]\leq\rho_{\stextrm{max}},\quad \forall j\in\mathcal{U}, && \label{eq:o2_cons6}\\
			&\pUAV{i}[n]\leq\rho_{\stextrm{max}},\quad \forall i\in\mathcal{V}, && \label{eq:o2_cons7}\\
			&\pUE{jk}[n]\geq0,\quad \forall j\in\mathcal{U},~\forall k\in\mathcal{B}, && \label{eq:o2_cons8}\\
			&\pUAV{i}[n]\geq0,\quad \forall i\in\mathcal{V}, && \label{eq:o2_cons9}\\
			&z_{id}[n]\Bigg(\sum_{j=1}^{K}\sum_{k=1}^{B}\alpha_{ijk}[n]\rFH{ijk}[n]-\rBH{id}[n]\Bigg)\leq0, && \nonumber\\
			&\hspace{3.8cm}\forall i\in\mathcal{V},~\forall d\in\mathcal{D}, && \label{eq:o2_cons10}\\
			&\sum_{d=1}^{D}z_{id}[n]=1,\quad \forall i\in\mathcal{V}, && \label{eq:o2_cons11}\\
			&z_{id}[n]\geq0,\quad \forall i\in\mathcal{V},~\forall d\in\mathcal{D}. && \label{eq:o2_cons12}
		\end{flalign}
	\end{subequations}
	
	\par The formulated problem can be applied to the following two scenarios:
	\begin{enumerate}
		\item \textbf{Fly--Hover:}  {In this scenario, the UAVs hover at selected locations while they serve the users and are given a transition period to update their locations according to the latest user priorities. This operation allows the network to respond to updated user locations and service histories. The simulations use this scenario.}
		\item \textbf{Advance Planning:}  {In this scenario, the users remain fixed over a finite planning horizon, and all optimization variables are determined jointly for that horizon. The UAVs may serve users while they move.} %
		Doppler effects associated with UAV motion are assumed to be compensated at the physical layer and are therefore not included in the system model.
	\end{enumerate}
	\section{PROPOSED SOLUTION} \label{sec:sol}
	\par Problem \eqref{eq:original_optimization} is mixed-integer due to constraint \eqref{eq:o2_cons3} and is highly nonconvex owing to \eqref{eq:o2_obj}, \eqref{eq:o2_cons5}, and \eqref{eq:o2_cons10}. To address these challenges, we decompose the original problem into several optimization subproblems over distinct blocks of variables and employ AO in conjunction with SCA.
	\par  {For a maximization problem, SCA replaces the objective with a concave global lower bound tight at the expansion point and nonconvex constraints with conservative convex surrogates. In particular, first-order Taylor expansions yield global upper bounds for concave functions and lower bounds for convex functions \cite{vandenberghe2004convex}. Slack variables and function decompositions facilitate these approximations.}
	\subsection{Fronthaul Scheduling}
	\par Given $(\mathbf{Q},\mathbf{P},\mathbf{Z})$, we formulate the first subproblem at time slot $n$ with respect to $\mathbf{A}$ as
	\begin{align} 
		\max_{\mathbf{A}} \; &\sum_{i=1}^{M}{\sum_{j=1}^{K}{\sum_{k=1}^{B}{W_{j}[n]\alpha_{ijk}[n]\rFH{ijk}[n]}}} &&  \label{eq:sub1}\\
		\textrm{s.t.:~} 
		&\eqref{eq:o2_cons1}\!-\!\eqref{eq:o2_cons3},\ \eqref{eq:o2_cons10}{.} && \nonumber
	\end{align}
	\par  {With $(\mathbf Q,\mathbf P,\mathbf Z)$ fixed, \eqref{eq:sub1} is a mixed-integer linear program, since the objective and all constraints other than the binary constraint are affine. It can therefore be solved with an MIP solver. We propose two alternative methods to obtain binary schedules without an MIP solver.}
	\subsubsection{Reward Method} \label{sec:rewpen}
	\par {For $\mathbf{x}\in\mathbb{R}_{+}^{L}$ satisfying $\sum_{\ell=1}^{L}x_\ell\le m$, with positive integer $m$, and any $p>1$,
		\[
		\|\mathbf{x}\|_p^p
		=\sum_{\ell=1}^{L}x_\ell^p
		\le\left(\sum_{\ell=1}^{L}x_\ell\right)^p
		\le m^p,
		\]
		with equality iff one element in $\mathbf{x}$ is $m$. Thus, maximizing the $\ell_p^p$-norm promotes concentrated assignments.
		
}
	\par {Since the scheduling variables lie in $[0,1]$ and Since the maximum number of resources that can be assigned is an integer, we exploit this property by adding the quadratic reward $\lambda\sum_{i,j,k}\alpha_{ijk}^2[n]$, to promote concentrated assignments.}
	\par To preserve convexity, the reward is replaced by its first-order Taylor approximation, defined for scalar-valued differentiable $f(\mathbf{x})$ at $\mathring{\mathbf{x}}$ as
	\begin{equation}
		\FOTE_{\mathring{\mathbf{x}}}\!(f(\mathbf{x})) \triangleq f(\mathring{\mathbf{x}})+\nabla\! f(\mathring{\mathbf{x}})^{\mathsf T}(\mathbf{x}-\mathring{\mathbf{x}}).
		\label{eq:FOTE_definition}
	\end{equation}
	Based on this observation, the first subproblem is reformulated using the approximated reward as 
	\begin{subequations} \label{eq:sub11}
		\begin{align}
			\max_{\mathbf{A}}\;& \sum_{i=1}^{M}\sum_{j=1}^{K}\sum_{k=1}^{B}\Big(W_j[n]\alpha_{ijk}[n]\rFH{ijk}[n] \nonumber\\
			&\qquad +\lambda\FOTE_{\mathring{\alpha}_{ijk}[n]}\!\left(\alpha_{ijk}[n]^2\right)\Big) \label{eq:sub11_obj}\\
			\textrm{s.t.:~}\quad &\eqref{eq:o2_cons1},\ \eqref{eq:o2_cons2},\ \eqref{eq:o2_cons10} \nonumber\\
			&0\le\alpha_{ijk}[n]\le1,\quad \forall i\in\mathcal{V},~\forall j\in\mathcal{U},~\forall k\in\mathcal{B}{.} \label{eq:sub11_cons3}
		\end{align}
	\end{subequations}
	{The reward magnitude is controlled by $\lambda\ge0$. The convex quadratic is linearized at the preceding solution $\mathring{\alpha}_{ijk}[n]$ using \eqref{eq:FOTE_definition} as}
	\begin{equation}
		\FOTE_{\mathring{\alpha}_{ijk}[n]}\!\left(\alpha_{ijk}[n]^2\right)=2\mathring{\alpha}_{ijk}[n]\alpha_{ijk}[n]-\big(\mathring{\alpha}_{ijk}[n]\big)^2{.}
		\label{eq:reward_taylor}
	\end{equation}
	\par   {As a heuristic, we may start with a small $\lambda$ and increase its value if the relaxed solution remains fractional. In our simulations, this procedure consistently yields nearly binary scheduling solutions.}

	\subsubsection{Bypass Method}
	\label{sec:bypass}
	\par  {With fixed rates, if we remove the backhaul constraints and relax the integrality requirement in \eqref{eq:sub1}, the problem reduces to an LP over the bipartite matching polytope defined by \eqref{eq:o2_cons1}, \eqref{eq:o2_cons2}, and \eqref{eq:sub11_cons3}. Its vertices are binary \cite{bertsimas1997introduction,lau2011iterative}, so a binary optimum exists. However, fractional optima may also exist if multiple binary schedules attain the same objective value. To make \eqref{eq:o2_cons10} redundant in the first AO iteration, we initialize fronthaul powers uniformly, several orders of magnitude below backhaul powers, and verify that}
	\begin{equation}
		\sum_{k=1}^{B}\max_{j\in\mathcal{U}}\rFH{ijk}[n] \leq \rBH{id}[n],
		\quad \forall i\in\mathcal{V},~\forall d\in\mathcal{D}.
	\end{equation}
	This sufficient condition ensures that the backhaul constraints are inactive for every feasible scheduling solution in the first iteration.
	{Two types of fractional optima may arise under this initialization. The first occurs when two or more users have the same objective coefficient for a given UAV--band pair. Exact ties of this type are unlikely in heterogeneous wireless environments because channel conditions and user priorities generally differ. We therefore do not address them explicitly.}
	\par  {The second type occurs when different band assignments have the same objective value. To mitigate this issue, we multiply the objective terms on band $k$ by distinct positive weights $T_k$. These weights generally break inter-band ties, while new exact ties are unlikely in heterogeneous systems. The modified objective may lead to a suboptimal solution of the original problem. We accept this tradeoff and evaluate a simple choice of weights in Section~\ref{sec:sim}.}
	\par  {This mechanism tends to favor bands with larger $T_k$. Under the identical-band assumptions of our model, a common permutation of the bands can be applied to the scheduling and power variables of all users. Such a permutation preserves feasibility and the original objective value.}
	\par  {We solve the scheduling subproblem only in the first AO iteration and then freeze the schedule throughout the subsequent trajectory and power updates. This reduces computational complexity but may degrade performance because the schedule can no longer adapt to changes in UAV positions and power allocations.}
	\par  {To mitigate this limitation, we raise the proportional-fair weights to the exponent $\eta>1$ only in the initial scheduling step. A larger exponent increases the relative differences among user priorities, so users with lower historical rates receive greater emphasis in the initial schedule. The original weights are retained in the other subproblems. Related fairness criteria have been studied in \cite{mo2002fair}. Section~\ref{sec:sim} evaluates the fairness--throughput tradeoff.}
	\par The modified scheduling problem for bypass method is given below. The rates, fairness weights, and backhaul association variables are fixed during this step:
	\begin{align}
		\max_{\mathbf{A}} \;& \sum_{i=1}^{M}\sum_{j=1}^{K}\sum_{k=1}^{B}T_k(W_j[n])^\eta\alpha_{ijk}[n]\rFH{ijk}[n] \label{eq:sub12}\\
		\textrm{s.t.:~}\quad &\eqref{eq:o2_cons1},~\eqref{eq:o2_cons2},~\eqref{eq:sub11_cons3},~\eqref{eq:o2_cons10}{.} \nonumber
	\end{align}
	\subsection{Trajectory Optimization} \label{traj}
	Given $(\mathbf{A},\mathbf{P},\mathbf{Z})$, we formulate the second subproblem with respect to $\mathbf{Q}$ {as follows:}
	\begin{align}
		\max_{\mathbf{Q}} \;& \sum_{i=1}^{M}{\sum_{j=1}^{K}{\sum_{k=1}^{B}{W_{j}[n]\alpha_{ijk}[n]\rFH{ijk}[n]}}}  \label{eq:sub2}\\
		\textrm{s.t.:~}\quad &\eqref{eq:o2_cons4},\ \eqref{eq:o2_cons5},\ \eqref{eq:o2_cons10}{.} \nonumber
	\end{align}
	\par The second subproblem is nonconvex due to the objective and constraints \eqref{eq:o2_cons5} and \eqref{eq:o2_cons10}. Slack variables and suitable first-order approximations are employed to handle these nonconvexities. First, we rewrite $\rFH{ijk}[n]$ as 
	\begin{subequations}
		\begin{equation}
			\rFH{ijk}[n] = \varphi_{ik}(\pUEv{k}[n],\zeFHv{i}[n])-\psi_{ijk}(\pUEv{k}[n],\zeFHv{i}[n]), \label{eq:R_rewrite1}
		\end{equation}
		\begin{align}
			\varphi_{ik}(\pUEv{k}[n],\zeFHv{i}[n]) &\triangleq\log_{2}\!\bigg(\sum_{\ell=1}^{K} \pUE{\ell k}[n]\GFH{i\ell}[n]+\sigma^2\bigg), \label{eq:fronthaul_phi}\\
			\psi_{ijk}(\pUEv{k}[n],\zeFHv{i}[n]) &\triangleq\log_{2}\!\bigg(\sum_{\ell=1,\,\ell\ne j}^{K} \pUE{\ell k}[n]\GFH{i\ell}[n]+\sigma^2\bigg), \label{eq:fronthaul_psi}\\
			\pUEv{k}[n] &\triangleq[p_{1k}^{\stextrm{UE}}[n],\ldots,p_{Kk}^{\stextrm{UE}}[n]]^\mathsf{T},\\
			\zeFHv{i}[n] &\triangleq[\zeFH{i}{1}[n,n],\ldots,\zeFH{i}{K}[n,n]]^\mathsf{T}.
		\end{align}
	\end{subequations}
	{The four logarithmic functions depend on the corresponding transmit-power and squared-distance vectors. In each subproblem, we omit arguments that are fixed and retain those that are optimization variables when necessary for clarity. All arguments may be omitted if the dependence is unambiguous. We introduce four sets of slack variables:}
	\begin{subequations}
		\begin{align}
			& u_{ij}[n] \ge {{\frac{1}{H^2 + s_{ij}[n]}}} \quad \forall i\in\mathcal V,~\forall j\in\mathcal U \label{eq:slackset2_cons2}\\
			& s_{ij}[n] \le \zeFH{i}{j}[n,n] \quad \forall i\in\mathcal V,~\forall j\in\mathcal U \label{eq:slackset2_cons3}\\
			& w_{id}[n] \ge {{\frac{1}{H^2 + y_{id}[n]}}} \quad \forall i\in\mathcal V,~\forall d\in\mathcal D \label{eq:slackset2_cons4}\\
			& y_{id}[n] \le \zeBH{i}{d}[n,n] \quad \forall i\in\mathcal V,~\forall d\in\mathcal D{.} \label{eq:slackset2_cons5}
		\end{align}
		For convenience, we define the slack-variable vectors
		\begin{align}
			\mathbf{u}_i[n] &\triangleq[u_{i1}[n],\ldots,u_{iK}[n]]^\mathsf{T} \\
			\mathbf{w}_d[n] &\triangleq{[w_{d1}[n],\ldots,w_{dM}[n]]}^\mathsf{T}{.}
		\end{align}
		These vectors will be used in the sequel to construct upper bounds on the logarithmic rate functions. {The reciprocal terms are defined on the domain $H^2+s_{ij}[n]>0$ and $H^2+y_{id}[n]>0$.}
	\end{subequations}
	\par Using the slack-variable constraints on $u_{i\ell}[n]$ and $s_{i\ell}[n]$, $\psi_{ijk}(\zeFHv{i}[n])$ is upper-bounded as
	\begin{multline}
		\psi_{ijk}(\zeFHv{i}[n]) \le \psi_{ijk}^{\supUB}(\mathbf{u}_i[n])\\\triangleq \log_{2}\!\bigg( \sum_{\ell=1,\,\ell\neq j}^{K} \rho_0 \pUE{\ell k}[n] u_{i\ell}[n] +\sigma^2 \bigg){.} \label{eq:R_rewrite2}
	\end{multline}
	The upper bound $\psi_{ijk}^{\supUB}(\mathbf{u}_i[n])$ is concave with respect to the slack variables $\{u_{i\ell}[n]\}_{\ell\neq j}$ and must be linearized because it is subtracted in the maximization objective. {We denote its first-order Taylor approximation by $\psi_{ijk}^{\supS}(\mathbf{u}_i[n])$.} 
	\par  {We define ${\bf C} = \{u_{ij}[n], s_{ij}[n], w_{id}[n], y_{id}[n],\; i\in\mathcal{V}, j\in\mathcal{U}, d\in\mathcal{D}\}$ and ${\bf E} = \{u_{ij}[n], s_{ij}[n],\; i\in\mathcal{V}, j\in\mathcal{U}\}$ as the sets of slack variables. The second subproblem becomes}
	\begin{align}
		\max_{\mathbf{Q, E}} \; &\sum_{i=1}^{M}\sum_{j=1}^{K}\sum_{k=1}^{B} W_{j}[n]\alpha_{ijk}[n] 
		\Big(\varphi_{ik}(\zeFHv{i}[n])- \psi_{ijk}^{\supUB}(\mathbf{u}_i[n]) \Big) \label{eq:sub22}\\
		\textrm{s.t.:~}\quad &\eqref{eq:slackset2_cons2},\ \eqref{eq:slackset2_cons3},~\eqref{eq:o2_cons4},\ \eqref{eq:o2_cons5},\ \eqref{eq:o2_cons10}{.} \nonumber
	\end{align}
	\par  {Problem \eqref{eq:sub22} is equivalent to \eqref{eq:sub2} in the original variables if \eqref{eq:slackset2_cons2} and \eqref{eq:slackset2_cons3} are tight at the optimum (see the end of Section~\ref{traj}). However, the objective and constraints \eqref{eq:slackset2_cons3}, \eqref{eq:o2_cons5}, and \eqref{eq:o2_cons10} remain nonconvex. We use a concave lower bound for the objective and global upper bounds for the nonconvex constraint functions to preserve feasibility.}
	\par  {We linearize the concave components of \eqref{eq:slackset2_cons3} and \eqref{eq:o2_cons5} and the upper bound $\psi_{ijk}^{\supUB}$ at the preceding iterate. For loose slack constraints \eqref{eq:slackset2_cons2}--\eqref{eq:slackset2_cons5}, the corresponding bound values are used as expansion points.}

	\par  {For fixed transmit powers, define $\mathbf{x}=[x_1,\ldots,x_K]^{\mathsf T}$ with $x_r>-H^2$ for all $r\in\mathcal{U}$, and write}
	\begin{equation}
		\varphi_{ik}(\mathbf{x})
		\triangleq
		\log_2\bigg(
		\sigma^2+
		\sum_{r=1}^{K}
		\frac{\rho_0\pUE{rk}[n]}{H^2+x_r}
		\bigg).
		\label{eq:phi_auxiliary}
	\end{equation}
	{The function $\varphi_{ik}(\mathbf{x})$ is jointly convex, since it is a scaled log-sum-exp of the convex log-reciprocal terms and the constant noise term, with zero-power terms omitted.}
	
	\par  {Let $\qUAVprev{i}[n]$ and $\zeFHp{i}[n]$ denote the UAV position and corresponding squared-distance vector from the preceding SCA iteration, respectively.}
	{The gradient is given componentwise by}
	\begin{align}
		\frac{\partial\varphi_{ik}(\mathbf{x})}
		{\partial x_\ell}
		&=
		-\frac{\rho_0\pUE{\ell k}[n]}
		{\ln(2)\big(H^2+x_\ell\big)^2}
		\left(
		\sigma^2+
		\sum_{r=1}^{K}
		\frac{\rho_0\pUE{rk}[n]}
		{H^2+x_r}
		\right)^{-1}.
		\label{eq:gradientfqa}
	\end{align}
	
	\par  {Using \eqref{eq:FOTE_definition}, the global lower bound at $\zeFHp{i}[n]$ is}
	\begin{multline}
		{\varphi_{ik}(\zeFHv{i}[n])\ge\varphi_{ik}^{\supT}(\zeFHv{i}[n])\triangleq\FOTE_{\zeFHp{i}[n]}\!\big(\varphi_{ik}(\zeFHv{i}[n])\big).}\label{eq:FOTEq3}
	\end{multline}
	{Because the gradient entries are nonpositive and the squared distances are convex quadratic functions of $\qUAV{i}[n]$, this lower bound is concave in the UAV position.}	%
	\par  To derive a global upper bound on the left-hand side of the remaining nonconvex constraint \eqref{eq:o2_cons10}, we express the constraint equivalently as
	\begin{multline}
		-z_{id}[n]\rBH{id}[n]\le z_{id}[n]\sum_{j=1}^{K}\sum_{k=1}^{B}\alpha_{ijk}[n]\\\times\big( \psi_{ijk}(\zeFHv{i}[n]) -\varphi_{ik}(\zeFHv{i}[n])\big).
		\label{eq:FOTEq4}
	\end{multline}
	{For $z_{id}[n]\ge0$, a conservative approximation requires an upper bound for the fronthaul rate and a lower bound for the backhaul rate. The fronthaul upper bound is $\varphi_{ik}^{\supS}(\mathbf u_i[n])-\psi_{ijk}^{\supT}(\zeFHv{i}[n])$. Thus, the bounds are reversed relative to those used in the objective.}
	Recalling that $\rBH{id}[n] = \Phi_d(\zeBHv{d}[n])-\Psi_{id}(\zeBHv{d}[n])$,
	a lower bound on the backhaul rate is obtained as $\Phi_d^{\supT}(\zeBHv{d}[n])-\Psi_{id}^{\supS}(\mathbf{w}_d[n])$, where the first term is a first-order Taylor lower bound and the second is a slack-variable upper bound. Thus, constraint \eqref{eq:o2_cons10} is conservatively approximated by
	\begin{multline}
		z_{id}[n]\Bigg(\sum_{j=1}^{K}\sum_{k=1}^{B}\alpha_{ijk}[n]\big( \varphi_{ik}^{\supS}(\mathbf{u}_i[n]) -\psi_{ijk}^{\supT}(\zeFHv{i}[n])\big)\\
		-\Phi_d^{\supT}(\zeBHv{d}[n]) +\Psi_{id}^{\supS}(\mathbf{w}_d[n])\Bigg)\le0,\quad\forall i\in\mathcal V,~\forall d\in\mathcal D. \label{eq:FOTEq5}
	\end{multline}
	
	\par The final formulation of the second subproblem is
	
	\begin{subequations}\label{eq:sub23}
		\begin{align}
			\max_{\mathbf{Q},\mathbf{C}}\quad &\sum_{i=1}^{M}\sum_{j=1}^{K}\sum_{k=1}^{B}W_j[n]\alpha_{ijk}[n]\big( \varphi_{ik}^{\supT}(\zeFHv{i}[n]) -\psi_{ijk}^{\supS}(\mathbf{u}_i[n]) \big)\label{eq:sub23_obj}\\
			\textrm{s.t.:~}\quad &\eqref{eq:slackset2_cons2},\ \eqref{eq:slackset2_cons4}, \eqref{eq:o2_cons4},\ \eqref{eq:FOTEq5} \nonumber\\
			&s_{ij}[n]-\FOTE_{\qUAVprev{i}[n]}\!\big(\zeFH{i}{j}[n,n]\big)=0,\nonumber\\ &\hspace*{25ex}\forall i\in\mathcal V,~\forall j\in\mathcal U\label{eq:sub23_cons2}\\
			&y_{id}[n]-\FOTE_{\qUAVprev{i}[n]}\!\big(\zeBH{i}{d}[n,n]\big)=0,\nonumber\\ &\hspace*{25ex}\forall i\in\mathcal V,~\forall d\in\mathcal D\label{eq:sub23_cons2.1}\\
			&d_{\stextrm{min}}^2-\FOTE_{(\qUAVprev{i}[n],\qUAVprev{j}[n])}\!\big(\zeUU{i}{j}[n,n]\big)\le0,\nonumber\\ &\hspace*{25ex}\forall i,j\in\mathcal V,~i\ne j. \label{eq:sub23_cons4}
		\end{align}
	\end{subequations}
	It remains to discuss the tightness of the slack-variable constraints in problem \eqref{eq:sub23}. Constraints \eqref{eq:sub23_cons2} and \eqref{eq:sub23_cons2.1} enforce equality with the first-order lower bounds of the corresponding squared distances, which become exact at a fixed point of the SCA procedure. 
	\par  {If $u_{ij}[n]$ decreases toward its lower bound, the objective improves or remains unchanged, and the approximate backhaul constraints \eqref{eq:FOTEq5} are relaxed, since the associated logarithmic upper bounds are nondecreasing in $u_{ij}[n]$. Thus, there always exists an optimal solution that satisfies \eqref{eq:slackset2_cons2} with equality. However, the constraint may remain loose if the corresponding variable does not affect any scheduled rate or backhaul constraint, e.g., when the associated UE has zero transmit power on all bands.}
	\par Similarly, \(w_{id}[n]\) does not appear in the objective, and reducing it toward its lower bound relaxes the approximate backhaul constraints involving the corresponding interference term \(\Psi_{\ell d}^{\supS}\). Hence, an optimal solution satisfying \eqref{eq:slackset2_cons4} with equality always exists, although this constraint may remain loose when further reducing \(w_{id}[n]\) has no effect on feasibility.

	\subsection{Power Planning and Backhaul Scheduling}
	Given $(\mathbf{A},\mathbf{Q})$, we formulate the third and final subproblem with respect to $(\mathbf{P},\mathbf{Z})$ as follows:
	\begin{align}
		\max_{ \mathbf{P}, \mathbf{Z}} \;& \sum_{i=1}^{M}{\sum_{j=1}^{K}{\sum_{k=1}^{B}{W_{j}[n]\alpha_{ijk}[n]\rFH{ijk}[n]}}}  \label{eq:subproblem3}\\
		\textrm{s.t.:~}
		&\eqref{eq:o2_cons6}\!-\!\eqref{eq:o2_cons12}{.} \nonumber
	\end{align}
	It is worth noting that, in this formulation, no constraint is imposed to ensure that unscheduled power variables remain zero, in order to avoid excessive complexity. 
	\par Although this enlarges the feasible set of the optimization problem, any feasible solution can be equivalently transformed into one in which the transmit powers associated with unscheduled transmissions are set to zero. Specifically, by exploiting the resulting reduction in interference, the transmit powers of scheduled transmissions can be appropriately adjusted to preserve their achievable rates. Such adjustments can be obtained by solving the corresponding system of linear power-control equations after we have established a solution for the joint problem in a time slot. 
	\par Moreover, since the interference experienced by scheduled transmissions is reduced, the resulting power requirements do not exceed those of the original solution and, hence, remain within the prescribed power constraints. Consequently, omitting the aforementioned constraints does not affect the optimal value of the weighted sum-rate objective.
	\par The third subproblem is nonconvex due to \eqref{eq:subproblem3} and \eqref{eq:o2_cons10}. $\rFH{ijk}[n]$ is again expressed as $\varphi_{ik}(\pUEv{k}[n])-\psi_{ijk}(\pUEv{k}[n])$. For the objective function, $\varphi_{ik}(\pUEv{k}[n])$ is concave with respect to the power variables and requires no modification. However, $-\psi_{ijk}(\pUEv{k}[n])$ is convex with respect to the power variables and needs to be linearized. The objective then becomes a concave lower bound on \eqref{eq:subproblem3}. 
	\par For constraint \eqref{eq:o2_cons10}, $\rFH{ijk}[n]$ is decomposed in the same manner as in the objective. Here,  $\varphi_{ik}(\pUEv{k}[n])$ is instead linearized, while $-\psi_{ijk}(\pUEv{k}[n])$ is kept unchanged. The result provides a global upper bound for the left-hand side of \eqref{eq:o2_cons10}. Based on this discussion, the resulting formulation for subproblem 3 is
	\begin{subequations}\label{eq:subproblem31}
		\begin{align}
			\begin{split}
				&\max_{\mathbf{P}, \mathbf{Z}}\;
				\sum_{i=1}^{M}\sum_{j=1}^{K}\sum_{k=1}^{B} W_{j}[n]\alpha_{ijk}[n]\big(\varphi_{ik}(\pUEv{k}[n])\\
				&\qquad -\, \FOTE_{\mathring{\mathbf{p}}_k^{\stextrm{UE}}[n]}\!\big(\psi_{ijk}(\pUEv{k}[n])\big)\big)
			\end{split}\label{eq:sub31_con1}\\
			\textrm{s.t.:\quad}& \eqref{eq:o2_cons6}\!-\!\eqref{eq:o2_cons9},\ \eqref{eq:o2_cons11},~\eqref{eq:o2_cons12} \nonumber\\
			& z_{id}[n]\Bigg(\sum_{j=1}^{K}\sum_{k=1}^{B}\alpha_{ijk}[n]\rFHUB{ijk}[n]
			- \rBH{id}[n]\Bigg) \le 0, \nonumber \\
			& \hspace{4.2cm} \forall i\in\mathcal{V},~ \forall d\in\mathcal{D} \label{eq:sub31_con4}
		\end{align}
	\end{subequations}
	where $\rFHUB{ijk}[n] = \big(\FOTE_{\mathring{\mathbf{p}}_k^{\stextrm{UE}}[n]}\!\big(\varphi_{ik}(\pUEv{k}[n])\big)
	-\psi_{ijk}(\pUEv{k}[n])\big)$.
	Because $\varphi_{ik}$ is concave in the power vector, its first-order Taylor approximation gives a global upper bound. Hence, $\rFH{ijk}[n]\le \rFHUB{ijk}[n]$, and the bound is convex in $\pUEv{k}[n]$.
	\newline
	\newline
	\par  {Constraint \eqref{eq:sub31_con4} remains nonconvex. If we sum the constraints over all backhaul centers for each UAV, we obtain}
	\begin{multline}
		\sum_{d=1}^{D}{z_{id}[n]\Bigg(\sum_{j=1}^{K}{\sum_{k=1}^{B}{\alpha_{ijk}[n]\rFHUB{ijk}[n]}}-\rBH{id}[n]\Bigg)} = \\ 
		\sum_{j=1}^{K}{\sum_{k=1}^{B}{\alpha_{ijk}[n]\rFHUB{ijk}[n]}} -  \sum_{d=1}^{D}{z_{id}[n]\rBH{id}[n]} 
		\le 0, \; \forall i{.}
		\label{eq:sub3_ex2}
	\end{multline}
	\begin{theorem}\label{thm:1}
		Problem \eqref{eq:subproblem31} attains the same optimal objective value if constraint \eqref{eq:sub31_con4} is replaced by \eqref{eq:sub3_ex2}. 
	\end{theorem}
	\begin{proof}
		{The sum of the individual constraints \eqref{eq:sub31_con4} yields \eqref{eq:sub3_ex2}. Hence, every feasible solution of the original problem is also feasible for the aggregated problem, and the optimal value of the aggregated problem cannot be smaller.}
		\par  {Conversely, consider an aggregated optimum $(\widehat{\mathbf P},\widehat{\mathbf Z})$.}
		{The objective and backhaul rates are independent of $\mathbf Z$, whose remaining constraints are nonnegativity and the simplex constraints.}
		{Since the weights sum to one, the aggregate constraint bounds the fronthaul load of UAV $i$ by a weighted backhaul rate. Since}
		\begin{multline}
			\sum_{d=1}^{D}{\widehat{z}_{id}[n]\rBH{id}[n]} \le \sum_{d=1}^{D}{\widehat{z}_{id}[n]\max_{d}{(\rBH{id}[n])}} \\
			= \max_{d}{(\rBH{id}[n])}\sum_{d=1}^{D}{\widehat{z}_{id}[n]} = \max_{d}{(\rBH{id}[n])},
		\end{multline}
		there exists at least one backhaul center capable of supporting the entire fronthaul load of UAV $i$.
		\par  {For each UAV $i$, set $\widetilde z_{id}[n]=1$ for a backhaul center that attains the maximum rate and zero for all other centers. This assignment satisfies \eqref{eq:sub31_con4} and the simplex constraints. The power allocation $\widehat{\mathbf P}$ and the objective value remain unchanged.}
		{Thus the aggregated optimum is attainable in the original problem.}
		{The two optimal objective values are therefore equal.}
	\end{proof}
	\par  {Interference prevents a priori selection of the optimal backhaul based solely on proximity or channel estimation, unlike \cite{cicek2020backhaul}.}
	{Although \eqref{eq:sub3_ex2} remains nonconvex, Theorem~\ref{thm:1} allows us to discard the optimized $\mathbf Z$ and identify capable backhauls using the binary availability indicators $\theta_{id}[n]$ defined as}
	\begin{subequations}		\label{eq:BH_availability}
		\begin{align}
			&{\theta_{id}[n]} = 1, \;\;\; \text{if} \;\;\;\sum_{j=1}^{K}{\sum_{k=1}^{B}{\alpha_{ijk}[n]\rFH{ijk}[n]}} \le \rBH{id}[n] \\
			&{\theta_{id}[n]} = 0, \;\;\; \text{if} \;\;\;\sum_{j=1}^{K}{\sum_{k=1}^{B}{\alpha_{ijk}[n]\rFH{ijk}[n]}} > \rBH{id}[n], \\
			&{z_{id}[n]=\frac{\theta_{id}[n]}{\sum_{\ell=1}^{D}\theta_{i\ell}[n]}.}\label{eq:sub3_ex3} \end{align}
	\end{subequations}
	{The denominator is positive for every UAV by Theorem~\ref{thm:1}; this normalization enforces \eqref{eq:o2_cons11} and \eqref{eq:o2_cons12} for subsequent AO iterations.}

	\par {After AO iteration on this subproblem, we evaluate the availability indicators in \eqref{eq:BH_availability} using the final rates and after the entire problem has been solved for a time slot, to obtain a one-to-one backhaul-UAV association we use solution of the following linear program:}
	\begin{subequations}\label{eq:BH_matching_LP}
		\begin{align}
			\max_{\boldsymbol{\beta}}\quad
			&\sum_{i=1}^{M}\sum_{d=1}^{D}
			U_i[n]\beta_{id}[n]\\
			\mathrm{s.t.:}\quad
			&\sum_{d=1}^{D}\beta_{id}[n]\le1,
			&&\forall i\in\mathcal V,\\
			&\sum_{i=1}^{M}\beta_{id}[n]\le1,
			&&\forall d\in\mathcal D,\\
			&0\le\beta_{id}[n]\le {\theta_{id}[n]},
			&&\forall i,d\text{}
		\end{align}
	\end{subequations}
	where
	\begin{equation}
		U_i[n]=
		\sum_{j=1}^{K}\sum_{k=1}^{B}
		W_j[n]\alpha_{ijk}[n]r^{\mathrm{FH}}_{ijk}[n]
	\end{equation}
	is contribution of UAV $i$ in the objective function. Since the feasible
	region of \eqref{eq:BH_matching_LP} is an integral bipartite matching
	polytope, an optimal binary solution is guaranteed to be obtained.
	
	\par Although a UAV is unlikely to remain unassigned under the $D\ge M$ assumption, this possibility cannot be excluded. Any unassigned UAV is deactivated, and a system of linear equations is solved, setting corresponding fronthaul and backhaul powers of unassigned UAVs to zero to find valid transmission powers for other nodes.
	\par Returning to the power allocation subproblem, we now address the nonconvex term $\sum_{d=1}^{D}{z_{id}[n]\rBH{id}[n]}$ in \eqref{eq:sub3_ex2}. To this end, we first use $\rBH{id}[n]=\Phi_d(\pUAVv[n])-\Psi_{id}(\pUAVv[n])$, and the definitions of $\mathcal{S}_d[n]$ and $\mathcal{N}_{id}[n]$ to obtain
	\begin{equation}
		z_{id}[n]\rBH{id}[n]=
		z_{id}[n]\log_2\mathcal{S}_d[n]
		-z_{id}[n]\log_2\mathcal{N}_{id}[n].
	\end{equation}
	Leveraging the convex function $x\log(x/y)$, $x\ge0$, $y>0$, the first logarithmic term can be written as
	\begin{equation}
		z_{id}[n]\Phi_d(\pUAVv[n])=
		z_{id}[n]\log_{2}z_{id}[n]
		-z_{id}[n]\log_{2}\!\frac{z_{id}[n]}{\mathcal{S}_d[n]}.
	\end{equation}
	Similarly, the second logarithmic term may be rewritten as
	\begin{equation}
		z_{id}[n]\Psi_{id}(\pUAVv[n])=
		z_{id}[n]\log_{2}z_{id}[n]
		-z_{id}[n]\log_{2}\!\frac{z_{id}[n]}{\mathcal{N}_{id}[n]}.
	\end{equation}
	Substituting these expressions into $-z_{id}[n]\rBH{id}[n]$, {we obtain the following expression for the left-hand side:}
	\begin{equation}
		-z_{id}[n]\rBH{id}[n]=
		z_{id}[n]\log_{2}\!\frac{z_{id}[n]}{\mathcal{S}_d[n]}
		-z_{id}[n]\log_{2}\!\frac{z_{id}[n]}{\mathcal{N}_{id}[n]}.
		\label{eq:c-c}
	\end{equation}
	The final representation of \eqref{eq:c-c} is a difference of convex functions, in which the second term needs to be linearized around the values obtained in the previous iteration. To specify the joint expansion point, define $\mathbf{t}_{id}[n]\triangleq[z_{id}[n],(\pUAVv[n])^\mathsf{T}]^\mathsf{T}$ and $\mathring{\mathbf{t}}_{id}[n]\triangleq[\mathring{z}_{id}[n],(\mathring{\mathbf{p}}^{\stextrm{UAV}}[n])^\mathsf{T}]^\mathsf{T}$. The convex upper bound on $-z_{id}[n]\rBH{id}[n]$ is defined as
	\begin{multline}
		\chiUB{id}[n]
		=z_{id}[n]\log_{2}\!\frac{z_{id}[n]}{\mathcal{S}_d[n]}
		\\-\FOTE_{\mathring{\mathbf{t}}_{id}[n]}\!\Bigl[
		z_{id}[n]\log_{2}\!\frac{z_{id}[n]}{\mathcal{N}_{id}[n]}\Bigr].
		\label{eq:c-c1}
	\end{multline}
	\par We use the continuous extension $0\log_2(0/y)=0$ for $y>0$.
	Since the second relative-entropy term in \eqref{eq:c-c} is convex, its first-order Taylor approximation is a global lower bound. Consequently, $-z_{id}[n]\rBH{id}[n]\le\chiUB{id}[n]$.
	Finally, subproblem three is formulated as

	\begin{subequations}\label{eq:subproblem32}
		\begin{align}
			\begin{split}
				&\max_{\mathbf{P}, \mathbf{Z}}\;\sum_{i=1}^{M}\sum_{j=1}^{K}\sum_{k=1}^{B}W_j[n]\alpha_{ijk}[n]
				\\
				&\qquad\times\Big[\varphi_{ik}(\pUEv{k}[n])-\,\FOTE_{\mathring{\mathbf{p}}_k^{\stextrm{UE}}[n]}\!\big(\psi_{ijk}(\pUEv{k}[n])\big)\Bigr]
			\end{split}\label{eq:sub32_con1}\\
			&\textrm{s.t.:~} \eqref{eq:o2_cons6}\!-\!\eqref{eq:o2_cons9},\ \eqref{eq:o2_cons11}, \eqref{eq:o2_cons12} \nonumber\\
			& \sum_{j=1}^{K}\sum_{k=1}^{B}\alpha_{ijk}[n]\rFHUB{ijk}[n]
			+\sum_{d=1}^{D}\chiUB{id}[n]\le 0,\quad\forall i\in\mathcal{V}{.} \label{eq:sub32_con4}
		\end{align}
	\end{subequations}
	At this stage, all subproblems are convex and can be solved efficiently via convex optimization tools such as CVXPY \cite{cvxpy}.
	\begin{algorithm}[t!]
		\caption{Solving Problem \eqref{eq:original_optimization} at time slot $n$}
		\label{alg:alg1}
		\begin{algorithmic}[1]
			\State Initialize $\mathbf{A}^{(0)}, \mathbf{Q}^{(0)}, \mathbf{Z}^{(0)}$ feasibly, and set $m=1$
			\State Initialize $\mathbf{P}^{(0)}$ with a uniform, sufficiently small positive value
			\State Solve subproblem \eqref{eq:sub12} given $\{\mathbf{Q}^{(0)}, \mathbf{P}^{(0)}, \mathbf{Z}^{(0)}\}$ for $\mathbf{A}^{(1)}$
			\State \textbf{repeat:}
			\State Solve subproblem \eqref{eq:subproblem32} for given $\{\mathbf{A}^{(1)}, \mathbf{Q}^{(m-1)}\}$ and denote the solution by $\mathbf{P}^{(m)}, \mathbf{Z}^{(m)}$
			\State Discard $\mathbf{Z}^{(m)}$ and determine a new $\mathbf{Z}^{(m)}$ using \eqref{eq:sub3_ex3}
			\State Solve subproblem \eqref{eq:sub23} for given $\{\mathbf{A}^{(1)}, \mathbf{P}^{(m)}, \mathbf{Z}^{(m)}\}$ and denote the solution by $\mathbf{Q}^{(m)}$
			\State $m = m + 1$
			\State \textbf{until } the objective change is less than $\varepsilon>0$
		\end{algorithmic}
	\end{algorithm}
	\subsection{Algorithm and Convergence Analysis}	\label{sec:Algorithm}
	{Algorithm~\ref{alg:alg1} summarizes the proposed blockwise convexification and AO procedure.}
	\phantomsection\label{sec:conv}We next examine the objective values before and after the power-allocation and trajectory-optimization steps of Algorithm~\ref{alg:alg1}.
	For a fixed time slot $n$ and the schedule $\mathbf{A}^{(1)}$, let $\mathcal{J}(\mathbf{Q},\mathbf{P})$ denote the original objective in \eqref{eq:o2_obj}, which does not depend on $\mathbf{Z}$, and define $\mathcal{J}^{(m)}\triangleq\mathcal{J}(\mathbf{Q}^{(m)},\mathbf{P}^{(m)})$.
	Let $\widehat{\mathcal{J}}_{\mathrm{pow}}^{(m)}(\mathbf{P})$ and $\widehat{\mathcal{J}}_{\mathrm{pos}}^{(m)}(\mathbf{Q},\mathbf{C})$ denote the power and trajectory surrogate objectives in iteration $m$, respectively. Also, let $\mathbf{C}_{\mathrm{ref}}^{(m)}$ denote slack values at which the trajectory surrogate is tight at $\mathbf{Q}^{(m-1)}$ after updating $\mathbf{P}$. Assuming the expansion points are valid, the surrogates are global lower bounds and tight at these reference points, and each preceding solution remains feasible for the next subproblem, we obtain
	\begin{subequations}
		\begin{align}
			\mathcal{J}^{(m-1)} &=\widehat{\mathcal{J}}_{\mathrm{pow}}^{(m)}(\mathbf{P}^{(m-1)}) \label{eq:conv1}\\
			&\le\widehat{\mathcal{J}}_{\mathrm{pow}}^{(m)}(\mathbf{P}^{(m)}) \label{eq:conv2}\\
			&\le\mathcal{J}(\mathbf{Q}^{(m-1)},\mathbf{P}^{(m)}) \nonumber\\
			&=\widehat{\mathcal{J}}_{\mathrm{pos}}^{(m)}(\mathbf{Q}^{(m-1)},\mathbf{C}_{\mathrm{ref}}^{(m)}) \label{eq:conv3}\\
			&\le\widehat{\mathcal{J}}_{\mathrm{pos}}^{(m)}(\mathbf{Q}^{(m)},\mathbf{C}^{(m)}) \label{eq:conv4}\\
			&\le\mathcal{J}^{(m)}. \label{eq:conv5}
		\end{align}
	\end{subequations}
	
	{Here the fixed schedule is the one returned by the bypass method. We compare the original utility at successive iterations, rather than a modified scheduling objective.}
	{Equalities \eqref{eq:conv1} and \eqref{eq:conv3} follow from the tightness of the power and trajectory surrogates at their respective reference points. The inequality between them follows from the global lower-bound property of the power surrogate.}
	\par  {Inequalities \eqref{eq:conv2} and \eqref{eq:conv4} follow from surrogate optimization, provided preceding iterates are feasible. Inequality \eqref{eq:conv5} follows from the trajectory surrogate lower bound.}
	{Under these conditions at every iteration, $\mathcal J^{(m)}\ge\mathcal J^{(m-1)}$. Since the original objective is bounded above, the nondecreasing sequence of objective values converges to a finite limit.}
	A similar convergence proof has already been proposed in \cite{wu2018joint}. The same type of analysis for all other methods is applicable and they are convergent. 
	\section{Numerical Results} \label{sec:sim}
	{We evaluate six methods using Table~\ref{tab:sys_spec} over $N=200$ one-second slots, with $1\,\mathrm{Hz}$ access and backhaul bandwidths and proportional-fair weights updated from spectral efficiencies (bit/s/Hz). Users are approximately uniformly distributed, four backhaul centers occupy the region corners, and two UAVs start near the center, $100\,\mathrm{m}$ apart. We compare integrality, accumulated sum-rate, and fairness, and illustrate REWARD trajectories.}
	\begin{table}[t]
		\centering
		\caption{Simulation Parameters}
		\label{tab:sys_spec}
		\renewcommand{\arraystretch}{1.1}
		\setlength{\tabcolsep}{4pt}
		\begin{tabular}{|c|c|c|}
			\hline
			Number of users & $K$ & $10$ \\
			Number of UAVs & $M$ & $2$ \\
			Frequency bands & $B$ & $2$ \\
			Backhaul links & $D$ & $4$ \\
			Max. UAV displacement & $\epsilon_{\max}$ & $250$ m/slot \\
			Min. UAV separation & $d_{\min}$ & $100$ m \\
			UAV altitude & $H$ & $100$ m \\
			Max. transmit power & $\rho_{\max}$ & $0.2$ W \\
			Initial FH power & $p_{jk}^{\stextrm{UE}}$ & $10^{-9}$ W \\
			Initial BH power & $p_i^{\stextrm{UAV}}$ & $0.2$ W \\
			Initial scheduling & -- & $(MB)^{-1}$ \\
			Initial BH assignment & $z_{id}$ & $M^{-1}$ \\
			Reference gain & $\rho_0$ & $-60$ dB \\
			Noise power & $\sigma^2$ & $-110$ dBm \\
			Time slots & $N$ & $200$ \\
			PF update rate & $\beta$ & $0.2$ \\
			Separation coef. in \eqref{eq:sub12} & $T_k$ & $15-7.5(k-1)$ \\
			Deployment area & -- & $1200\times1200$ m$^2$ \\
			Optimization framework & -- & CVXPY (default) \\
			Solver & -- & MOSEK (default) \\
			Initial fairness weights & $W_j$ & $1,\ \forall j$ \\
			Integrality criterion & -- &
			$\sum_{ijk}\alpha_{ijk}(1-\alpha_{ijk}) \leq 0.001$ \\
			Convergence tolerance & $\varepsilon$ & $0.001$ \\
			\hline
		\end{tabular}
	\end{table}
	\par  {BAP (bypass-all proportional-fair weighting) uses $W_j[n]^\eta$ in all subproblems, whereas BFP (bypass-first proportional-fair weighting) uses it only in initial scheduling and retains $W_j[n]$ thereafter. The suffix specifies $\eta$.}
	
	\par\begin{enumerate}
		\item \textbf{Method 1 (MIP):}  {AO is performed over \eqref{eq:sub1}, \eqref{eq:sub23}, and \eqref{eq:subproblem32}. The scheduling subproblem is solved with the MOSEK MIP solver \cite{mosek} as the baseline.}
		\item \textbf{Method 2 (BAP1):}  {Problem \eqref{eq:sub12} is solved once with $\eta=1$. The schedule is then fixed throughout the trajectory and power updates, as described in Section~\ref{sec:bypass}.}
		\item \textbf{Method 3 (FRAC):} { The binary constraint in \eqref{eq:sub1} is relaxed, and AO is performed over all three subproblems.}
		\item \textbf{Method 4 (REWARD):}  {The reward method \eqref{eq:sub11} is used with $\lambda=10$. If the integrality criterion in Table~\ref{tab:sys_spec} is violated, $\lambda$ is multiplied by 10 and the optimization for that slot is restarted. AO is performed over all three subproblems.}
		\item \textbf{Method 5 (BAP3):}  {The bypass method is used with $\eta=3$. After the schedule is fixed, the cubed proportional-fair weights are retained in the trajectory and power subproblems.}
		\item \textbf{Method 6 (BFP3):}  {Algorithm~\ref{alg:alg1} is used with $\eta=3$ in \eqref{eq:sub12}. The schedule is then fixed, and the original proportional-fair weights are used in the trajectory and power subproblems.}
	\end{enumerate}
	\begin{figure}[!t]
		\centering
		\begin{adjustbox}{max width=\columnwidth}
			\input{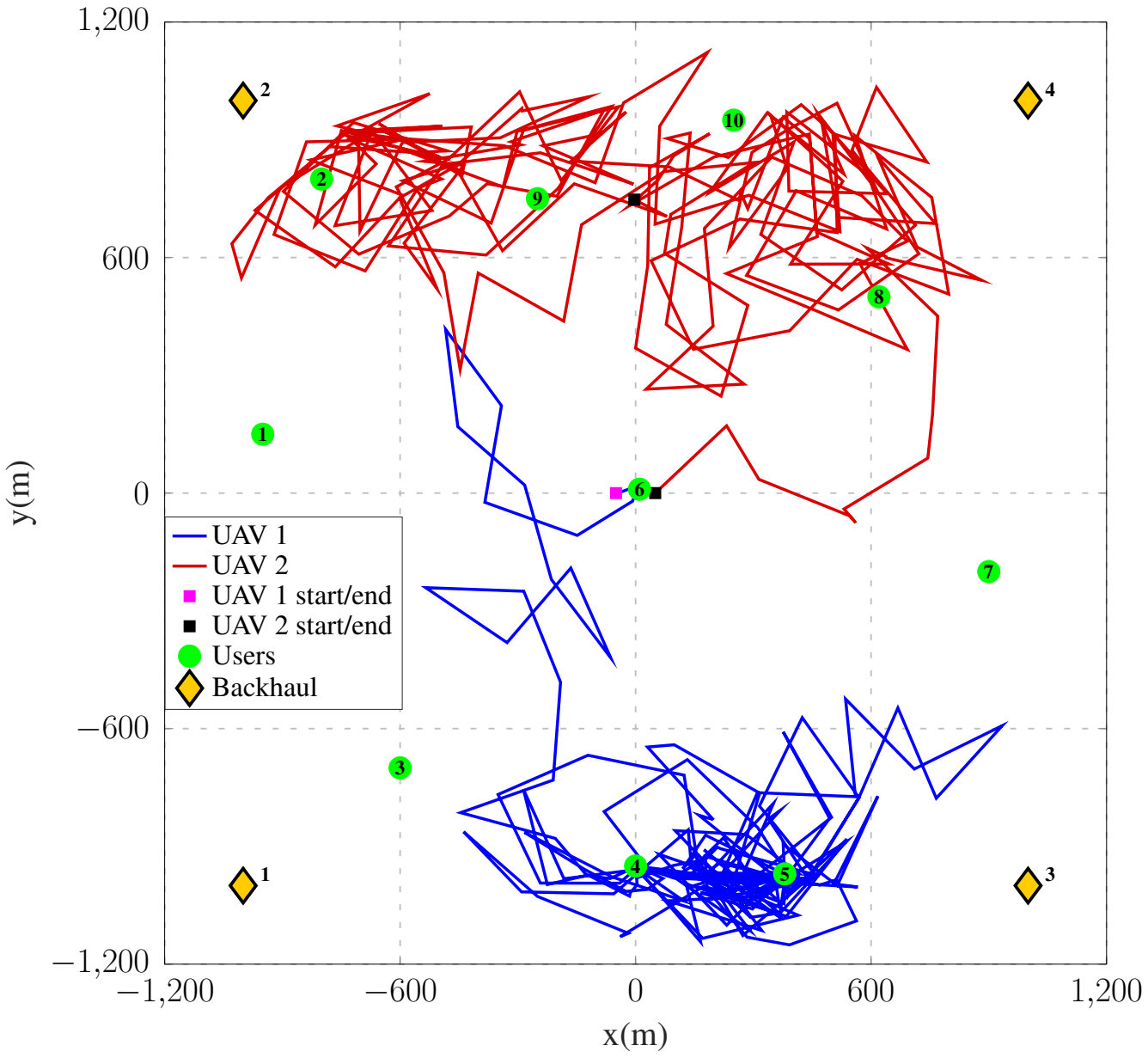}
		\end{adjustbox}
		\caption{ UAV trajectories, user locations, and backhaul centers for the REWARD method.}
		\label{fig:sim2traj}
	\end{figure}
	
	{Figure~\ref{fig:sim2traj} illustrates the UAV trajectories obtained with REWARD, together with the user and backhaul locations. The two UAVs exhibit a clear spatial separation, which is consistent with the interference-aware nature of the optimization problem. Close proximity may increase interference over shared frequency bands and reduce the achievable uplink rates. The trajectories thus reflect a balance between coverage and interference.}
	\par  {The UAVs also move across the service area in response to user locations and proportional-fair priorities. The weights account for historical user rates and encourage service to users with comparatively low rates, rather than exclusive service to nearby users with favorable channel conditions. This behavior promotes a more balanced level of service across the network. The UAVs also appear to move toward different backhaul centers, which illustrates the additional degree of freedom that backhaul selection provides in the joint mobility and resource allocation problem.}
	\begin{figure}[!t]
		\centering
		\begin{adjustbox}{max width=\columnwidth}
			\input{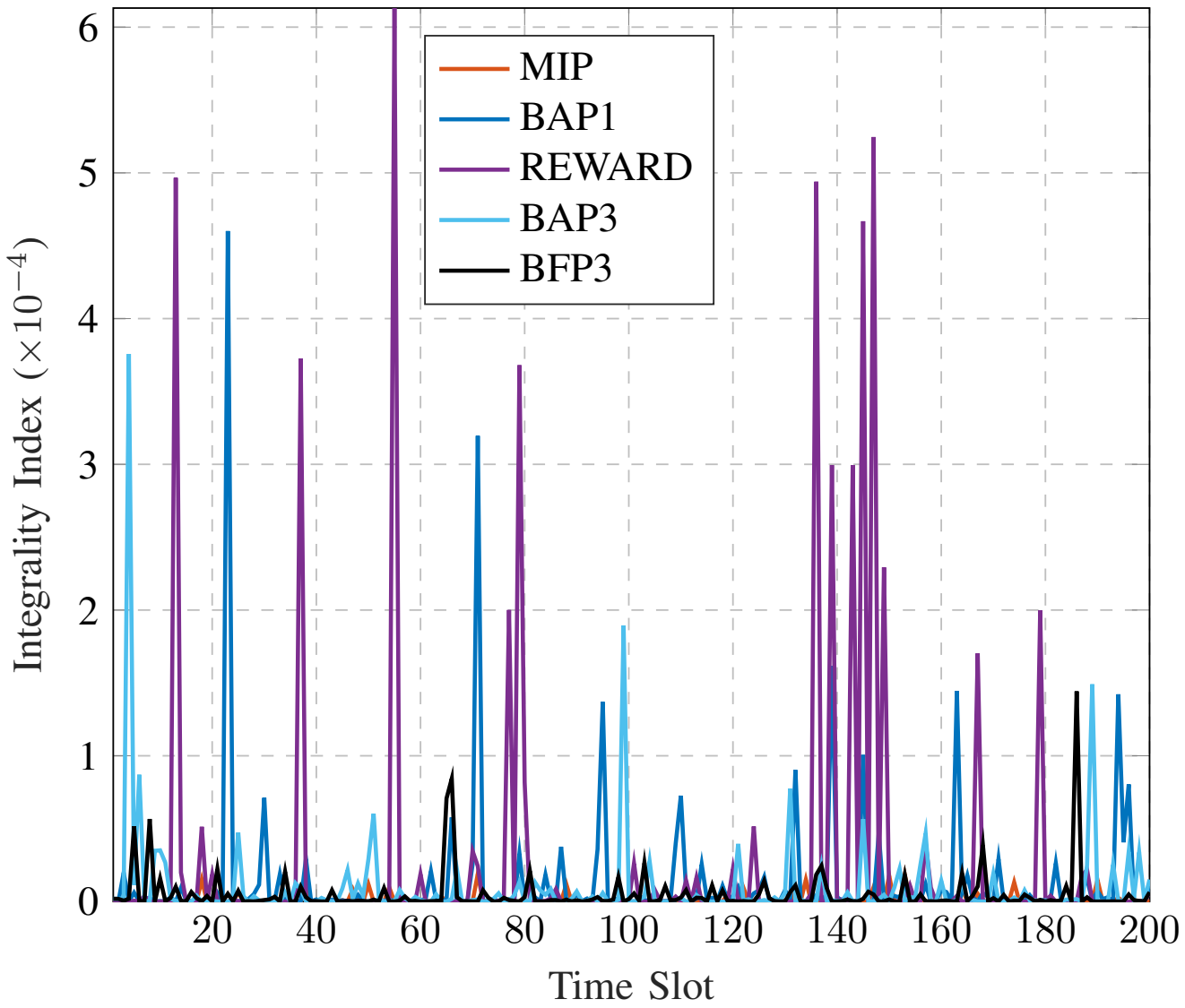}
		\end{adjustbox}
		\caption{Scheduling-integrality measure for all introduced methods except FRAC.}
		\label{fig:integrality}
	\end{figure}
	\par To assess the integrality of the scheduling solutions obtained by the different methods, we define the following measure for each time slot:
	\begin{equation*}
		I[n]\triangleq\sum_{i=1}^{M}\sum_{j=1}^{K}\sum_{k=1}^{B}\alpha_{ijk}[n](1-\alpha_{ijk}[n]).
	\end{equation*}
	{For $0\le\alpha_{ijk}[n]\le1$, $I[n]$ is nonnegative and equals zero if and only if all scheduling variables are binary. Figure~\ref{fig:integrality} shows the evolution of $I[n]$ for all methods except FRAC, which explicitly relaxes the binary constraint. The maximum over the five methods and all slots is approximately $6\times10^{-4}$. Since every summand is nonnegative, this implies $\alpha_{ijk}[n]\lesssim0.0006$ or $\alpha_{ijk}[n]\gtrsim0.9994$ for every $i,j,k$. Thus, the reported schedules are nearly binary even for the proposed methods that do not require MIP.}
	\begin{table}[!t]
		\centering
		\caption{Accumulated sum-rate over $200$ time slots for all $6$ methods.} 
		\label{tab:reportsim2}
		\small
		\begin{tabular}{|c|c|}
			\hline
			Method & Accumulated Sum-Rate (bit)\\
			\hline
			MIP & $1155.4$ \\
			BAP1 & $1180.7$   \\
			FRAC & $1731.5$   \\
			REWARD & $1222.3$  \\ 
			BAP3 & $1107.4$  \\
			BFP3 & $1282.9$    \\
			\hline
		\end{tabular}
	\end{table}
	\par  {Table~\ref{tab:reportsim2} compares the accumulated sum-rates of the six methods. As expected, FRAC achieves the highest sum-rate because the binary scheduling constraint is relaxed. Among the other methods, BFP3 achieves the highest accumulated sum-rate, which exceeds those of MIP and BAP1 by approximately $11.0\%$ and $8.7\%$, respectively. Its advantage over BAP3 suggests that the modified fairness weights may be more beneficial if they are used only in the initial scheduling step. REWARD also performs competitively and exceeds MIP, BAP1, and BAP3.}
	\par
\begin{figure}[!t!]
		\centering
		\begin{adjustbox}{max width=\columnwidth}
			\input{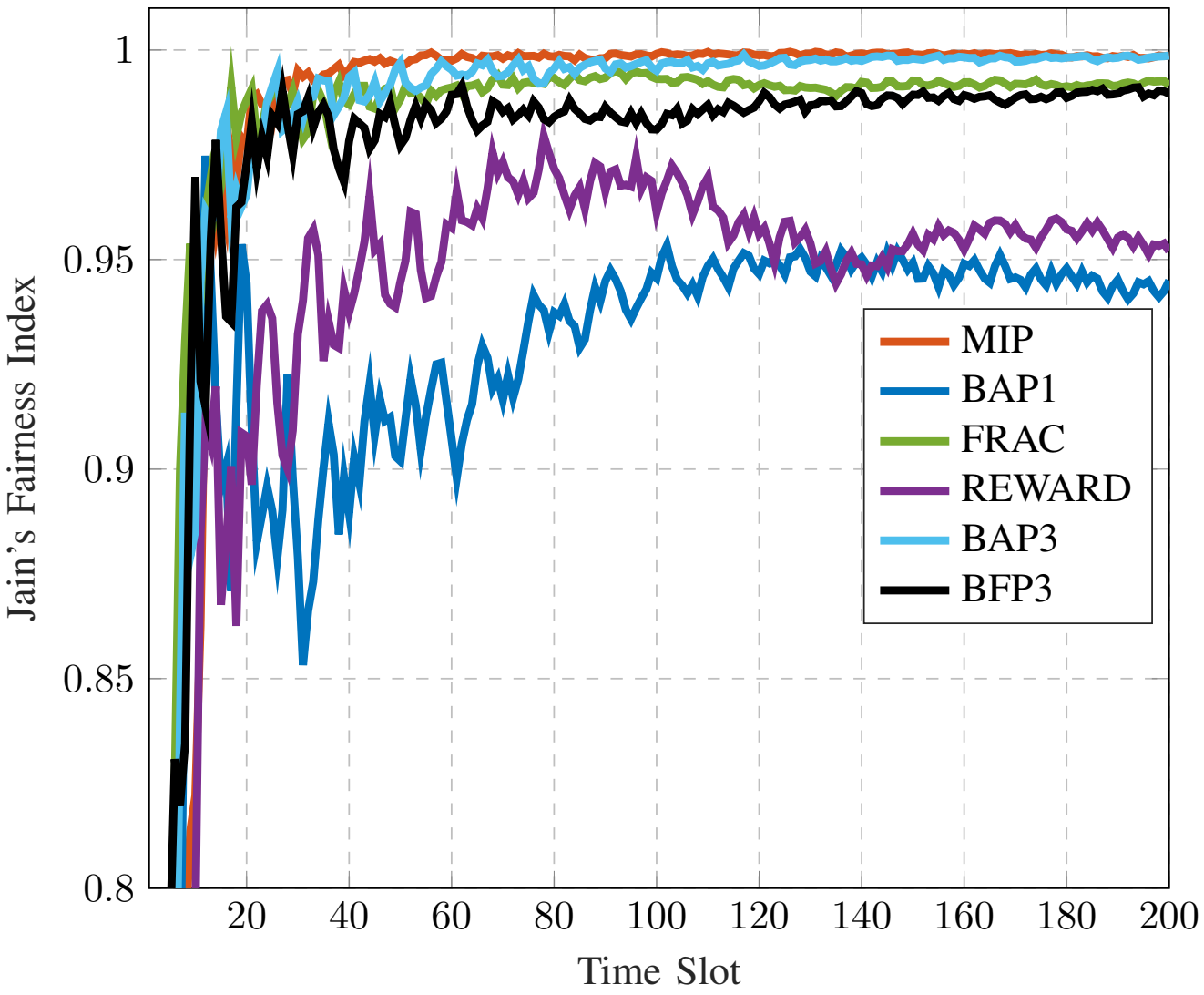}
		\end{adjustbox}
		\caption{Jain's fairness index as a function of time for Methods~1--6.}
		\label{fig:sim2Jain}
	\end{figure}

  {Fig.~\ref{fig:sim2Jain} illustrates the evolution of Jain's fairness index over the 200 time slots for the six methods. The index is calculated from each user's cumulative rate up to the corresponding slot. Table~\ref{tab:reportsim2} reports the accumulated sum-rates. As Fig.~\ref{fig:sim2Jain} shows, all methods achieve a final fairness index of approximately $0.94$ or higher, and BAP1 exhibits the lowest value. The comparison with BAP1 in Fig.~\ref{fig:sim2Jain} and Table~\ref{tab:reportsim2} indicates that the different proportional-fair exponents in the BFP3 subproblems substantially improve both user fairness and total sum-rate.}
	Conversely, the reward-based method ranks lowest among the evaluated schemes {in terms of fairness}. This behavior is expected, as incorporating additional reward terms causes its optimization objective to deviate from the primary proportional-fair weighted sum-rate objective. 
	\par
\begin{figure}[!t]
		\centering
		\begin{adjustbox}{max width=\columnwidth}
			\input{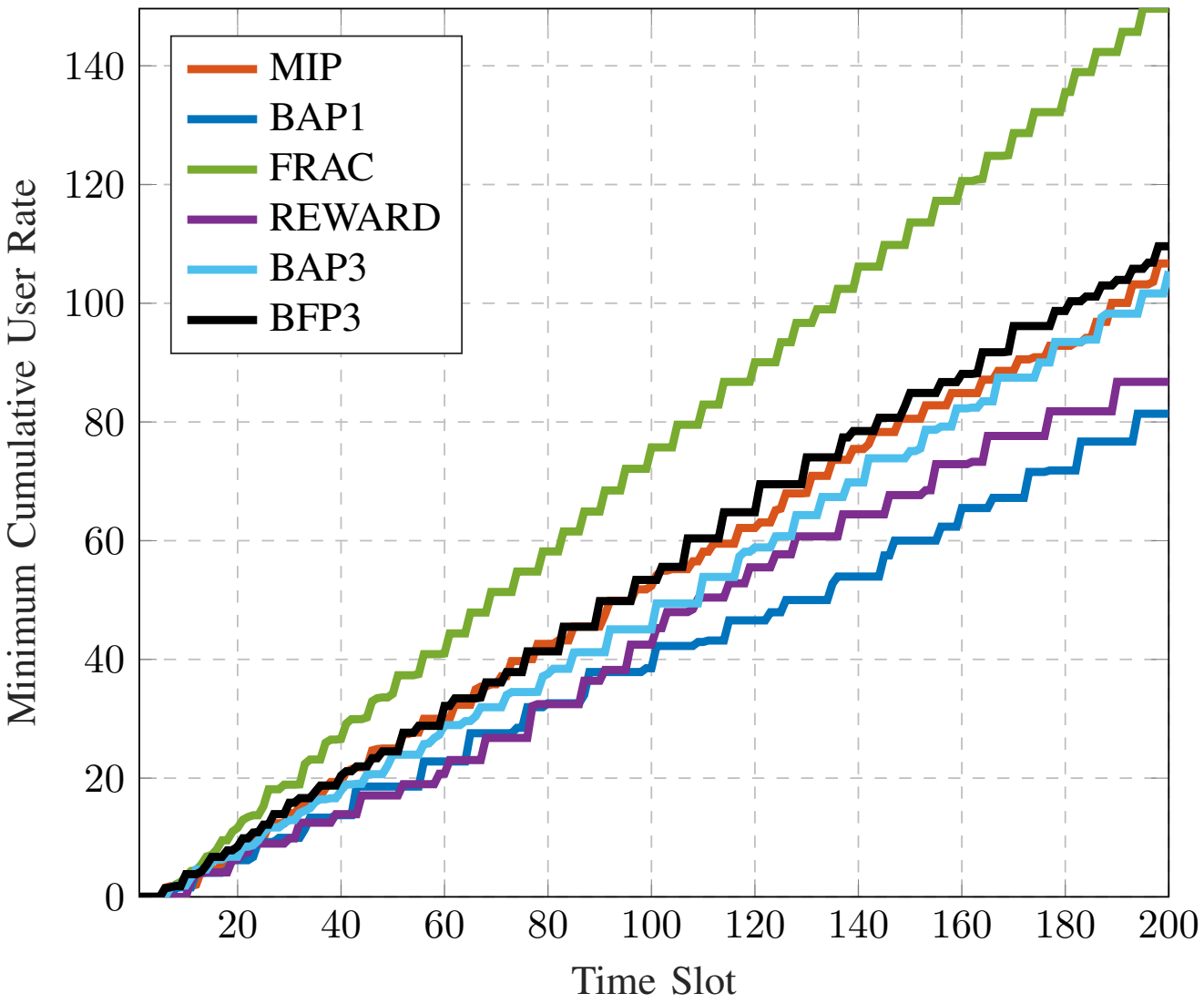}
		\end{adjustbox}
		\caption{Minimum cumulative user rate as a function of time for Methods~1--6}
		\label{fig:sim2minrate}
	\end{figure}

   {Figure~\ref{fig:sim2minrate} shows the minimum cumulative rate across users at each time slot. At the end of the simulation, BFP3 exceeds MIP and BAP3 in this metric and thus provides better service to the least-served user in this scenario. Moreover, BFP3 achieves a higher accumulated sum-rate than BAP3. These results highlight the benefit of different fairness exponents across subproblems, since a higher fairness index alone does not necessarily imply a higher rate for the least-served user.}
	\par Another even more interesting result is perceived by observing the horizontal widths in this {step-like figure}, where the width shows the delay a minimally-served user experiences until receiving service again. As expected, methods with more emphasis on fairness, such as FRAC, BAP3, and BFP3 have lower average delay compared with BAP1 and REWARD. 
	\section{Conclusions} \label{sec:con}
	This paper addressed the joint optimization of user--band scheduling, UAV trajectories, and power allocation in UAV-enabled multi-band wireless networks supported by multiple backhaul donors. To tackle the resulting mixed-integer nonconvex optimization problem, an alternating optimization framework incorporating successive convex approximation was developed. The proposed framework preserves feasibility while ensuring monotonic improvement in the objective function across successive iterations. A key analytical result established the equivalence between the original per-donor backhaul constraints and an aggregated backhaul constraint, allowing donor selection to be deferred until after solving the optimization problem without compromising optimality. Furthermore, two computationally efficient scheduling schemes were developed to circumvent mixed-integer programming while yielding feasible binary scheduling decisions in each time slot and maintaining competitive network performance.
	\bibliographystyle{IEEEtran}   
	\bibliography{ref.bib} 
\end{document}